\documentclass[letterpaper, 10pt, conference]{IEEEtran}
\IEEEoverridecommandlockouts

\usepackage{cite}
\usepackage{amsmath,amssymb,amsfonts}
\usepackage{graphicx}
\usepackage{booktabs}
\usepackage{tabularx}
\usepackage{url}
\usepackage[hidelinks]{hyperref}
\usepackage{xcolor}
\usepackage{subcaption}
\usepackage{microtype}    % better text justification
\usepackage{bigfoot} % for \blfootnote
\usepackage{multirow}
\usepackage{threeparttable}
\usepackage{graphicx}
\usepackage{colortbl}
\usepackage{xcolor}

\definecolor{hi2}{RGB}{0,104,55}    % dark green  ≥70%
\definecolor{hi1}{RGB}{120,198,121} % light green 50–69%
\definecolor{mid}{RGB}{255,255,191} % yellow      30–49%
\definecolor{lo1}{RGB}{253,174,97}  % orange      10–29%
\definecolor{lo2}{RGB}{215,25,28}   % red          <10%

\begin{document}

\title{Inferring Freight Topologies from Large-Scale Expressway OD Search Records}

% Search-based Functional Classification of Expressway Interchanges　Search-based Hub Discovery

% \title{Inferring Hierarchical Freight Topologies by Vehicle Class
% from Large-Scale Expressway Origin-Destination Records}
\author{
    \IEEEauthorblockN{Hangli Ge\IEEEauthorrefmark{1}, Souma Sato\IEEEauthorrefmark{2}, 
    Kazuma Hatano\IEEEauthorrefmark{1}, 
    Yuta Tanaka \IEEEauthorrefmark{3},
    Takeshi Kawasaki\IEEEauthorrefmark{3},
    Noboru Koshizuka\IEEEauthorrefmark{1}}
    \IEEEauthorblockA{
\IEEEauthorrefmark{1}Interfaculty Initiative in Information Studies; The University of Tokyo}
\IEEEauthorblockA{\IEEEauthorrefmark{2}Graduate School of Interdisciplinary Information Studies, The University of Tokyo\\
% \IEEEauthorrefmark{3}Operation Division ITS Promotion Department, East Nippon Expressway Company Limited, Japan} 
\IEEEauthorrefmark{3}East Nippon Expressway Company Limited, Japan} 
\IEEEauthorrefmark{3}\{y.tanaka.ag, t.kawasaki.ab\}@e-nexco.co.jp\\
\IEEEauthorrefmark{1}\IEEEauthorrefmark{2}\{hangli.ge, soma.sato, kazuma.hatano, noboru\}@koshizuka-lab.org;
}
\makeatletter
\def\blfootnote{\xdef\@thefnmark{}\@footnotetext}
\makeatother
\maketitle

\blfootnote{This work has been accepted for the industry track of The IEEE International Conference on Intelligent Transportation Systems (IEEE ITSC 2026)}

\begin{abstract} 
Understanding how different freight vehicle classes utilize expressway infrastructure is critical for logistics planning, traffic management, and infrastructure investment. While modern ITS technologies make large-scale vehicle trajectory collection technically feasible through ETC systems, nationwide ETC datasets remain difficult to access due to privacy constraints, operational restrictions, and massive data management requirements. As a result, obtaining comprehensive spatiotemporal freight movement patterns at the national scale remains challenging. This paper proposes a privacy-preserving approach for inferring freight demand topologies from large-scale expressway search records. Using over origin-destination-time (ODT) search tensor collected across 2,728 interchanges (ICs) for one year, we construct vehicle-specific OD demand networks and project search demand onto the national expressway graph. Demand loads are accumulated on network edges and statistically significant backbone structures are extracted using the Disparity Filter. The inferred topologies reveal distinct spatial organizations among freight vehicle classes. Furthermore, a a multi-hop OD hand-off analysis uncovers a hierarchical logistics structure linking port transportation, long-haul freight movement, and regional distribution through shared interchange hubs. 
\end{abstract}
% 67 million 


% ================================================================
\section{Introduction}
\label{sec:intro}
Expressway network carries a high volume of mixed
freight and passenger traffic, of which freight vehicles
are legally classified into categories that correspond to distinct cargo types, regulatory constraints, and operational patterns. Medium trucks handle general cargo on shorter regional routes. Large trucks  dominate long-haul inter-city transport along expressway mainlines. Extra-large trucks including heavy-duty container vehicles, are restricted to designated corridors and cluster near ports and logistics parks. Given nationwide logistics demand, we consider freight transportation on the expressway network to be inherently hierarchical in both spatial scale and logistics function. In practice, major interchange (IC) hubs often serve as warehousing, consolidation, and transshipment centers where freight is transferred between vehicle classes operating at different spatial ranges. Such interactions imply the existence of a latent multi-layer logistics topology embedded within expressway OD flows. Understanding this hidden structure is essential for transportation optimization, freight hub planning, fleet management, and demand-responsive logistics operations

While the functional roles of interchange hubs could potentially be inferred through the integration of ETC records, logistics company databases, warehouse locations, and other geospatial datasets, such analyses require extensive cross-domain data fusion and are often restricted by privacy, security, and data-sharing constraints. As a result, identifying the hierarchical organization of freight transportation at the national scale remains challenging. In contrast, this study utilizes large-scale expressway route search OD records as a privacy-preserving and readily available proxy for logistics demand~\cite{ma2016understanding,matsunaga2023improving,kosugi2022traffic}, enabling the inference of vehicle-specific freight topologies and the discovery of latent hub-mediated logistics structures without relying on trajectory-level observations~\cite{lin2025diffusion}.

% Despite the structural heterogeneity across vehicle classes, the organization of freight transportation is inherently hierarchical in both spatial scale and logistics function. In practice, major IC hubs often serve as warehousing, consolidation, and transshipment centers where freight is transferred between different vehicle classes operating at different spatial scales. Such interactions imply a latent multi-layer logistics topology embedded within expressway OD flows. However, existing studies have rarely investigated how vehicle-specific freight networks are connected through these shared hubs, and the resulting hierarchical freight structure remains largely uncharacterized.

% Medium trucks~(Type~3, $\leq$8~t gross) handle general cargo
% on shorter regional routes.
% Large trucks~(Type~4, $>$8~t) dominate long-haul inter-city
% transport along expressway mainlines.
% Extra-large trucks~(Type~5, $>$25~t or special cargo)---
% including heavy-duty container vehicles---are restricted to
% designated corridors and cluster near ports and logistics parks.

% Despite this structural heterogeneity, existing network-science studies of freight transportation have either aggregated all vehicle classes into a single network layer~\cite{barthelemy2011spatial} or focused on specific commodity flows without leveraging large-scale OD data at interchange resolution. Consequently, the hierarchical organization of freight mobility, where goods are transferred between vehicle classes through key interchange (IC) hubs, remains poorly understood.
While ETC or probe-vehicle or GPS datasets have enabled analyses of traffic demand, congestion propagation, and route choice on expressways, prior studies have largely focused on traffic states and operational performance rather than network topology inference. Moreover, topology extraction at the interchange level stratified by vehicle class has received little attention. To address this gap, this paper investigates two research questions. \textbf{RQ1: How to model large-scale expressway search records to infer vehicle-specific freight backbone topologies? RQ2: How do the inferred topologies differ across vehicle classes in both spatial and temporal dimensions? RQ3: How can IC hubs be identified, and which hubs emerge as the key consolidation and transfer nodes connecting different freight layers?} 

\section{Dataset and Approaches}
\label{sec:data}
\subsection{Dataset and OD Tensor Construction}
\begin{figure}[t] 
  \centering
  \includegraphics[height=1.5in, width=1\linewidth]{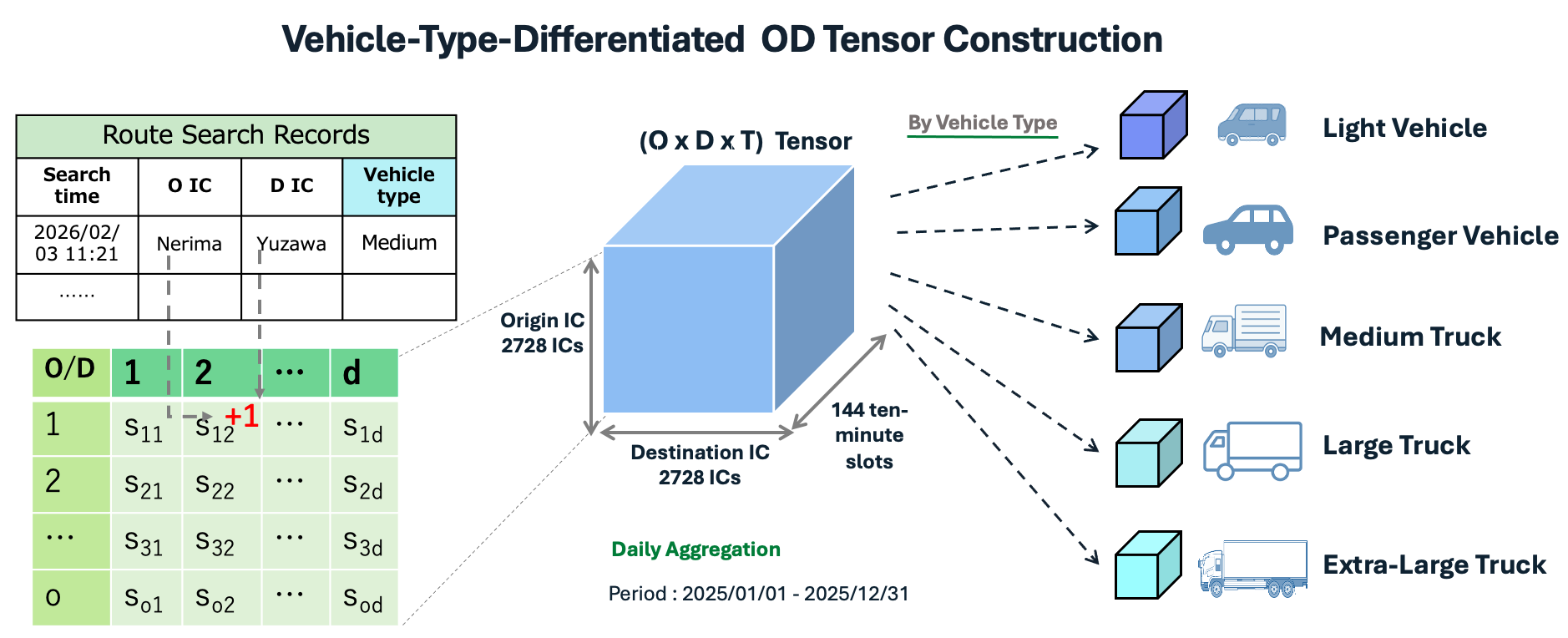}
\caption{Search records are aggregated into an OD tensor $\mathbf{X}\in\mathbb{R}^{O\times D\times T}$ and subsequently categorized into five vehicle classes for topology inference and freight network analysis.}
\label{fig:flow}
\end{figure}

Route search records are collected from the highway service \textit{DoRaPuRa} provided by the East Nippon Expressway Co., Ltd. (NEXCO East), where users input origin and destination ICs to query routes, travel times and tolls. Each record contains: origin IC index, destination IC index, query time, and vehicle type label. We utilized an anonymized expressway route-search OD dataset of 2025 for evaluation. It covering $N = 2{,}728$ interchange~(IC) nodes~\cite{ge2025origin, ge2024frtp}. Figure~\ref{fig:flow} shows the process flow. Vehicles are classified into five categories according to the Japanese expressway tolling scheme: \textbf{Light Vehicles; Standard Passenger Vehicles ;  Medium Trucks; Large Trucks; Extra-Large Trucks}. Throughout the paper, medium, large, extra-large trucks are collectively referred to as freight vehicles. The 144 ten-minute intervals (spans 24 hours) are modeled.

\begin{figure}[h] 
  \centering
  \includegraphics[height=1.2in, width=1\linewidth]{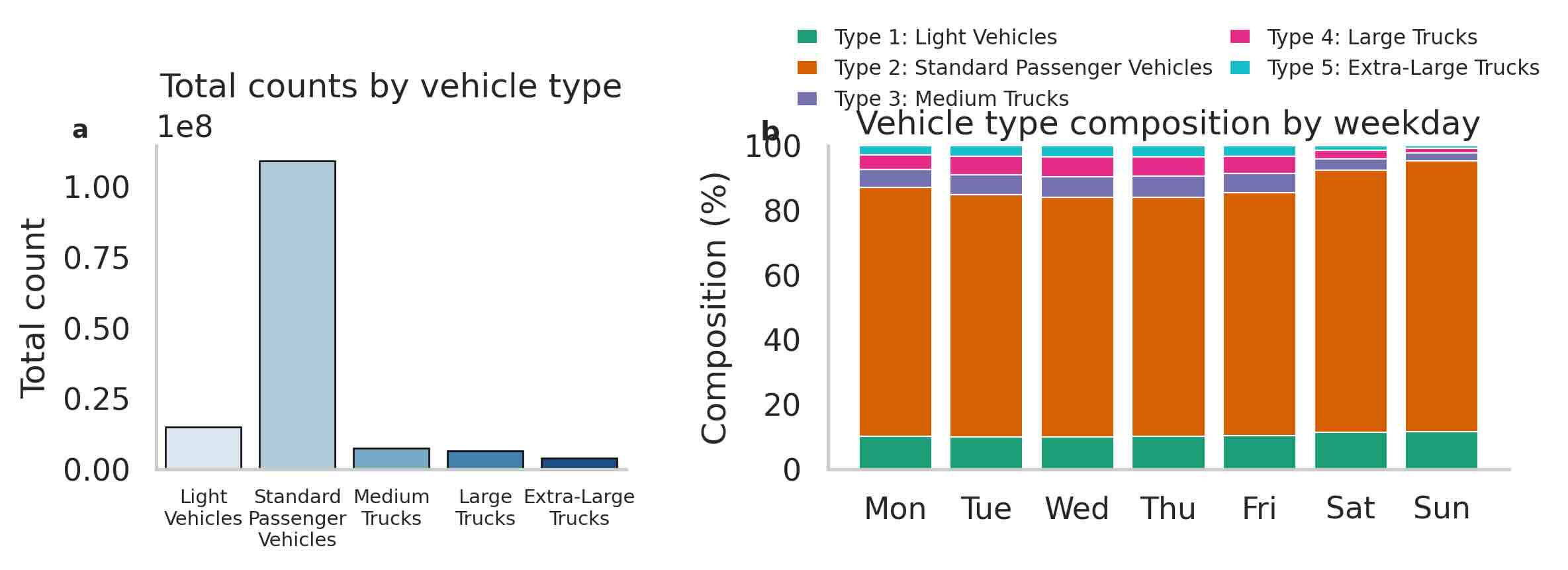}
\caption{Distribution of expressway search records by vehicle type (a) and weekdays (b).}
\label{fig:statis}
\end{figure}

Figure~\ref{fig:statis} presents the vehicle type based and week day based statistics. Since the vehicle type is set to Standard Passenger Vehicles by default, the dataset is strongly dominated by this type. While logistics types (Types~3--5) represent substantially smaller fractions of total demand. Though vehicle-type composition remains remarkably stable during weekdays, a noticeable shift occurs during weekends, where the share of passenger-related vehicle increases while freight-related vehicle classes decline. This pattern suggests reduced logistics activity and increased passenger-oriented travel demand on weekends. This skewed distribution reflects the underlying composition of expressway users and motivates vehicle-type-specific analyses rather than treating freight demand as a homogeneous flow.

% \begin{itemize}
%   \item \emph{Daytime} (06:00--18:00)
%   \item \emph{Nighttime} (18:00--06:00)
%   \item \emph{Late-night} (00:00--04:00;): a 4-hour
%     nighttime window targeted by Japan's freight incentive policy~\cite{NEXCO2023NightDiscount}.
% \end{itemize}
% Each window $\mathcal{T}$ yields a time-aggregated OD matrix
% $W^{(v)}_{\mathcal{T}} = \sum_{t \in \mathcal{T}} \mathcal{X}^{(v)}_{:,:,t}$
% on which backbone extraction is applied independently.
% Aggregating over all records yields a fifth-order OD tensor
% \begin{equation}
%   \mathcal{X} \in \mathbb{R}^{N \times N \times T \times 5}.
% \end{equation}
% For analysis, we sum over time slots to obtain a
% per-vehicle-type OD matrix
% $W^{(v)} \in \mathbb{R}^{N \times N}$ ($v = 1,\ldots,5$).
% The combined logistics matrix is
% $W^{\mathrm{log}} = W^{(3)} + W^{(4)} + W^{(5)}$,
% and the passenger matrix is $W^{\mathrm{pax}} = W^{(1)} + W^{(2)}$.
% \subsection{Backbone Extraction Methods}
\subsection{Backbone Extraction via Disparity Filter}
For each vehicle class $v$, the aggregated OD demand is represented as a weighted directed graph
$G^{(v)}=(V,E,W^{(v)})$, where $V$ denotes the set of expressway interchanges (ICs), $E$ the directed OD connections, and $W^{(v)}=\{w_{ij}\}$ the corresponding OD search volumes. The geographic coordinates of all ICs are obtained from the road network database and are used to compute the Haversine distance $d_{ij}$ for each OD pair.

To identify statistically significant demand structures, we apply the Disparity Filter~\cite{serrano2009extracting}. For node $i$, the outgoing strength is defined as $s_i=\sum_j w_{ij}$ with out-degree $k_i$. The normalized edge weight is computed as $p_{ij}=w_{ij}/s_i$, and its statistical significance under the null model is given by $\alpha_{ij}=(1-p_{ij})^{k_i-1}$. A directed edge $(i,j)$ is retained in the backbone if $\alpha_{ij}<\alpha_0$, where $\alpha_0=0.05$. For nodes with $k_i=1$, the unique outgoing edge is retained unconditionally because no statistical comparison is possible.
% Unlike global thresholding, 

The disparity filter preserves edges that carry disproportionately large demand relative to the total outgoing demand of each interchange, regardless of its absolute traffic volume. This local statistical criterion is particularly suitable for expressway freight networks, where major logistics hubs maintain numerous connections while regional interchanges typically exhibit only a few dominant freight corridors. 

% \subsection{Backbone Extraction via Disparity Filter}
% We treat each OD matrix as a weighted directed graph
% $G^{(v)} = (V, E, W^{(v)})$. IC geographic coordinates are obtained from the road network data. Haversine distances $d_{ij}$ are computed for each IC pair. Let $w_{ij}$ denote the observed OD flow from interchange $i$ to interchange $j$,
% and let $s_i = \sum_j w_{ij}$ be the out-strength of node $i$
% with out-degree $k_i$.
% We define the normalized edge weight as $ p_{ij} = w_{ij}/{s_i}$. The probability of observing a normalized weight
% greater than or equal to $p_{ij}$ is given by $  \alpha_{ij} = \left(1 - p_{ij}\right)^{k_i - 1}$.

% A directed edge $(i,j)$ is retained in the backbone if
% $\alpha_{ij} < \alpha_0 = 0.05$.
% If $k_i = 1$, the single outgoing edge is retained unconditionally, as no statistical comparison is possible.

% The disparity filter~\cite{serrano2009extracting} preserves edges that
% carry disproportionately large flow relative to a node's total
% out-strength, independently of absolute flow volume.
% This property makes it well-suited to heterogeneous hub-and-spoke expressway networks, where major interchanges concentrate flows across many destinations while minor nodes exhibit strong local routing preferences.
% ================================================================
\section{Results and Analysis}
The disparity filter is applied independently to 3 truck-type OD matrices, grouped into three time windows: Daytime (06:00--18:00), Nighttime (18:00--06:00), and Late-night (00:00--04:00), the latter corresponding to Japan's nighttime freight incentive policy\footnote{East Nippon Expressway Company Limited (NEXCO East), \textit{About the review of late-night discounts on Expressway}, available at \url{https://www.e-nexco.co.jp/en/pressroom/head_office/2023/0120/00012198.html} (accessed July 11, 2026)}. It yields three directed backbone graphs for comparative analysis.

\subsection{Backbone Topologies and Temporal Evolution}
Table~\ref{tab:topology} summarizes the backbone topology metrics for the three freight vehicle classes across three representative time periods extracted using the Disparity Filter ($\alpha_0=0.05$). Two complementary observations emerge.
\begin{table}[t]
\centering
\caption{Backbone topology metrics for different freight vehicle classes. $\bar{d}$: mean degree; $d_{\max}$: maximum degree; Comp.: connected components.}
\small
\setlength{\tabcolsep}{4pt}
\begin{tabular}{llrrrrr}
\toprule
\textbf{Vehicle} & \textbf{Period} &
\textbf{Edges} &
\textbf{Nodes} &
$\mathbf{\bar d}$ &
$\mathbf{d_{\max}}$ &
\textbf{Comp.}\\
\midrule

\multirow{3}{*}{Medium}
& Daytime    & \textbf{53,967} & 2,106 & 51 & \textbf{376} & 1\\
& Nighttime  & 14,056 & 1,986 & 14 & 186 & 2\\
& Late-night & \textbf{339} & \textbf{394} & 2 & 63 & \textbf{73}\\

\midrule

\multirow{3}{*}{Large}
& Daytime    & \textbf{46,929} & 2,100 & 44 & 342 & 2\\
& Nighttime  & 12,736 & 1,926 & 13 & 223 & 1\\
& Late-night & \textbf{731} & \textbf{633} & 2 & 68 & \textbf{58}\\

\midrule

\multirow{3}{*}{Extra-large}
& Daytime    & \textbf{30,313} & 2,044 & 29 & \textbf{393} & 1\\
& Nighttime  & 4,742 & 1,466 & 6 & 134 & 10\\
& Late-night & \textbf{272} & \textbf{383} & 1 & 26 & \textbf{115}\\

\bottomrule
\end{tabular}
\label{tab:topology}
\end{table}
\textbf{First, the inferred backbones exhibit clear structural differences across vehicle classes}. At the daytime, \textbf{medium trucks consistently form the most connected backbone}, achieving the highest hub concentration ($\bar{d}= 51; d_{\max}=376$), \textbf{Large trucks maintain relatively denser regional connectivity, whereas extra-large trucks generate sparser but highly concentrated backbone structures ($\bar{d}= 44; d_{\max}=342$)}. 

% associated with major logistics corridors. Together, these results suggest a hierarchical organization of freight transportation, with different vehicle classes serving distinct spatial and logistics functions.

\textbf{Second, all vehicle classes experience substantial temporal contraction from daytime to late-night}. It reveals a strong temporal contraction of freight backbone networks. From daytime to late-night, the number of backbone edges decreases by 99.37\%, 98.44\%, and 99.10\% for medium, large, and extra-large trucks, respectively. This indicates that nationwide freight demand becomes concentrated on a small number of essential expressway links during late-night operations. However, among vehicle classes, large trucks become the largest late-night backbone with 731 edges and 633 nodes, suggesting their stable role in long-haul freight transportation. In contrast, extra-large trucks exhibit the strongest fragmentation, with 115 connected components in the late-night period. This suggests that extra-large truck demand is more spatially concentrated and less continuously connected during overnight operations. Overall, these results quantitatively demonstrate a substantial reduction in nationwide freight activities during overnight periods.

As traffic demand decreases during nighttime, all backbone networks progressively contract, accompanied by reductions in both network connectivity and spatial coverage. By late-night, only a limited number of statistically significant backbone edges remain, primarily connecting major interchange hubs and high-demand freight corridors. The increasing network fragmentation observed in Table~\ref{tab:topology} indicates that freight movements become concentrated on a small number of essential expressway links during overnight operations.  These observations suggest that the inferred backbone topology captures not only the spatial distribution of freight demand but also the hierarchical organization of the nationwide logistics system across both vehicle classes and operational periods.

\subsection{Travel Distance Differentiation}

\begin{figure}[h] 
  \centering
  \includegraphics[height=2.5in, width=0.85\linewidth]{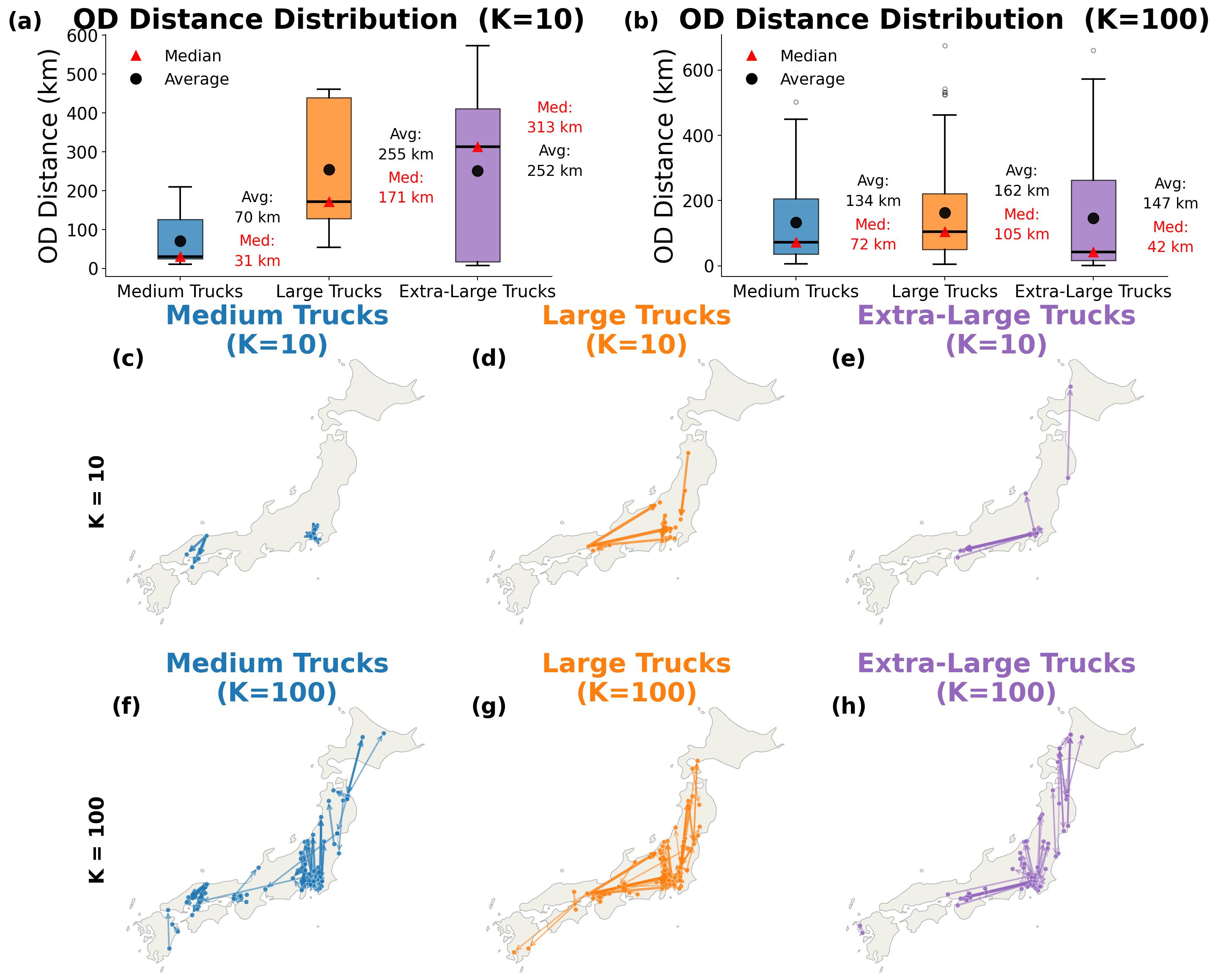}
\caption{Top-$K$ OD analysis by freight vehicle type.
           (a)(b) Distance distributions;
           triangles indicate mean, horizontal lines indicate median.
           (c)--(h) Geospatial OD patterns for each vehicle type}
\label{fig:dis_geo}
\end{figure}

Figure~\ref{fig:dis_geo}(a)(b) compares the OD distance distributions
of the top-$K$ highest-demand pairs for each freight vehicle class,
while Figure~\ref{fig:dis_geo}(c)--(h) visualize their spatial
distribution on the nationwide expressway network. At $K=10$, the three vehicle types exhibit clear functional
differentiation. Medium trucks concentrate on short-range regional distribution
(median: 31~km), large trucks  dominate inter-city corridors
(median: 171~km), and extra-large trucks  serve long-haul
logistics connecting major freight gateways (median: 313~km). When extended to $K=100$, the distributions converge substantially.
The median distance of extra-large trucks drops sharply from 313~km
to 42~km, revealing that only a small number of long-distance corridors
account for the highest-demand flows, while the broader freight demand
structure remains regional.
Together, these results reflect a hierarchical division of freight
functions: medium trucks handle last-mile and regional distribution,
large trucks form the inter-city backbone, and extra-large trucks
connect major logistics hubs through a limited set of high-demand
long-haul routes.

\vspace{-2pt}   
\subsection{Hierarchical Logistics Chain Inference}
Freight transportation is inherently hierarchical, with cargo transferred
between different vehicle classes at major interchange (IC) hubs.
For example, containers arriving at port gateways are typically relayed
to long-haul trucks before being distributed by regional vehicles.
We hypothesize that this hierarchy is embedded in the expressway OD
topology and can be recovered directly from large-scale route-search
demand.

To identify such relay relationships, we define a two-stage handoff chain
among truck classes. Let $\mathcal{O}(t,K)$ and $\mathcal{D}(t,K)$ denote
the top-$K$ origin and destination ICs of vehicle type $t$, ranked by
aggregated OD demand. The conditional destination set is defined as \vspace{-2pt}   
\[
\mathcal{D}(t,K|S)=
\operatorname{top\text{-}K}_{j\notin S}
\sum_{i\in S}w^{(t)}_{ij},
\]\vspace{-2pt}   
where $S$ is the upstream handoff node set. where $w^{(t)}_{ij}$ denotes the aggregated OD flow from interchange
$i$ to interchange $j$ for vehicle type $t$. The two-stage handoff chain is computed as
\begin{align}
H_1 &= \mathcal{D}(A,K)\cap\mathcal{O}(B,K),\\
H_2 &= \mathcal{D}(B,K|H_1)\cap\mathcal{O}(C,K).
\end{align}
Here, $H_1$ identifies ICs where freight is transferred from vehicle type
$A$ to $B$, while $H_2$ represents the subsequent transfer from $B$ to
$C$. All vehicle-type permutations were evaluated for
$K\in\{10,50,100,200\}$.

\definecolor{hi2}{RGB}{0,104,55}
\definecolor{hi1}{RGB}{120,198,121}
\definecolor{mid}{RGB}{255,255,191}
\definecolor{lo1}{RGB}{253,174,97}
\definecolor{lo2}{RGB}{215,25,28}

\newcommand{\hA}[1]{\cellcolor{hi2}\textcolor{white}{\textbf{#1}}}  % ≥70
\newcommand{\hB}[1]{\cellcolor{hi1}\textbf{#1}}                      % 50–69
\newcommand{\hC}[1]{\cellcolor{mid}#1}                               % 30–49
\newcommand{\hD}[1]{\cellcolor{lo1}#1}                               % 10–29
\newcommand{\hE}[1]{\cellcolor{lo2}\textcolor{white}{#1}}            % <10

\begin{table}[t]
\centering
\caption{2-Hop Handoff Overlap Rates $H_1/K$ and $H_2/K$ (\%). E=Extra-large, L=Large, M=Medium.}
\label{tab:2hop}
\setlength{\tabcolsep}{2pt}
\small
\begin{tabular}{lcccccccccccc}
\toprule
& \multicolumn{4}{c}{Day} & \multicolumn{4}{c}{Night} & \multicolumn{4}{c}{Late} \\
\cmidrule(lr){2-5}\cmidrule(lr){6-9}\cmidrule(lr){10-13}
Chain (Hop) & 10 & 50 & 100 & 200 & 10 & 50 & 100 & 200 & 10 & 50 & 100 & 200 \\
\midrule
E$\to$L ($H_1$) & \hE{0}  & \hC{38} & \hB{55} & \hB{64} & \hD{10} & \hC{48} & \hB{64} & \hA{70} & \hD{10} & \hC{48} & \hA{72} & \hA{77} \\
L$\to$M ($H_2$) & \hE{0}  & \hC{38} & \hC{39} & \hC{32} & \hD{10} & \hC{38} & \hD{27} & \hD{26} & \hD{20} & \hC{38} & \hD{24} & \hD{25} \\
\midrule
E$\to$M ($H_1$) & \hE{0}  & \hC{40} & \hB{54} & \hB{63} & \hD{10} & \hC{48} & \hB{60} & \hB{66} & \hD{10} & \hB{50} & \hB{58} & \hB{66} \\
M$\to$L ($H_2$) & \hE{0}  & \hC{32} & \hC{34} & \hC{31} & \hC{30} & \hD{28} & \hD{23} & \hD{25} & \hC{30} & \hD{24} & \hD{25} & \hD{24} \\
\midrule
L$\to$E ($H_1$) & \hD{20} & \hB{50} & \hB{61} & \hB{68} & \hD{10} & \hC{48} & \hB{65} & \hB{68} & \hD{20} & \hC{38} & \hB{64} & \hA{73} \\
E$\to$M ($H_2$) & \hD{10} & \hD{12} & \hD{21} & \hD{26} & \hD{10} & \hD{22} & \hD{27} & \hD{28} & \hD{10} & \hC{32} & \hD{24} & \hD{29} \\
\midrule
L$\to$M ($H_1$) & \hB{50} & \hB{68} & \hB{69} & \hA{74} & \hB{50} & \hB{68} & \hA{71} & \hA{71} & \hC{40} & \hA{70} & \hB{66} & \hB{70} \\
M$\to$E ($H_2$) & \hD{10} & \hD{20} & \hD{24} & \hD{22} & \hE{0}  & \hD{18} & \hD{21} & \hD{23} & \hE{0}  & \hD{10} & \hD{20} & \hD{25} \\
\midrule
M$\to$E($H_1$) & \hD{20} & \hB{54} & \hB{64} & \hB{68} & \hD{10} & \hB{52} & \hB{63} & \hB{67} & \hD{10} & \hC{46} & \hB{59} & \hB{66} \\
E$\to$L  ($H_2$) & \hD{10} & \hD{24} & \hD{20} & \hD{25} & \hC{30} & \hC{30} & \hD{26} & \hD{27} & \hC{40} & \hC{44} & \hC{35} & \hC{30} \\
\midrule
M$\to$L  ($H_1$) & \hB{60} & \hB{60} & \hB{68} & \hA{75} & \hC{40} & \hB{60} & \hB{69} & \hA{71} & \hC{40} & \hB{58} & \hB{67} & \hB{68} \\
L$\to$E  ($H_2$) & \hD{10} & \hD{14} & \hD{24} & \hD{23} & \hE{0}  & \hD{20} & \hD{22} & \hD{23} & \hE{0}  & \hD{10} & \hD{26} & \hD{25} \\
\bottomrule
\end{tabular}
\\\smallskip
{\footnotesize
\colorbox{lo2}{\textcolor{white}{$<$10}}\;
\colorbox{lo1}{10--29}\;
\colorbox{mid}{30--49}\;
\colorbox{hi1}{50--69}\;
\colorbox{hi2}{\textcolor{white}{$\geq$70}}.\quad
Day: 06:00--18:00;\; Night: 18:00--06:00;\; Late-night: 00:00--04:00.}
\end{table}
\vspace{-2pt}  

\subsection{Key Findings from Cross-Type Handoff Analysis}
Table~\ref{tab:2hop} summarizes the overlap rates of the first-hop
($H_1$) and second-hop ($H_2$) handoff analysis under different
vehicle-class combinations, temporal periods, and top-$K$ OD sets.

\textbf{Finding 1: First-hop transfers reveal stable logistics relay hubs.}
The first-hop overlap ($H_1$) increases consistently with $K$ and
frequently exceeds 60\% across vehicle-type combinations, indicating
stable relay relationships between freight classes.
During daytime, the strongest transitions are
Medium$\rightarrow$Large and Large$\rightarrow$Medium,
both reaching approximately 75\% at $K=200$.
In contrast, transitions originating from Extra-large trucks exhibit
limited overlap for small $K$ but increase steadily as $K$ grows,
suggesting that only a small number of high-demand interchange hubs
connect port-related transportation with the long-haul freight network.

\begin{figure}[h] 
  \centering
  \includegraphics[height=1.7in, width=0.95\linewidth]{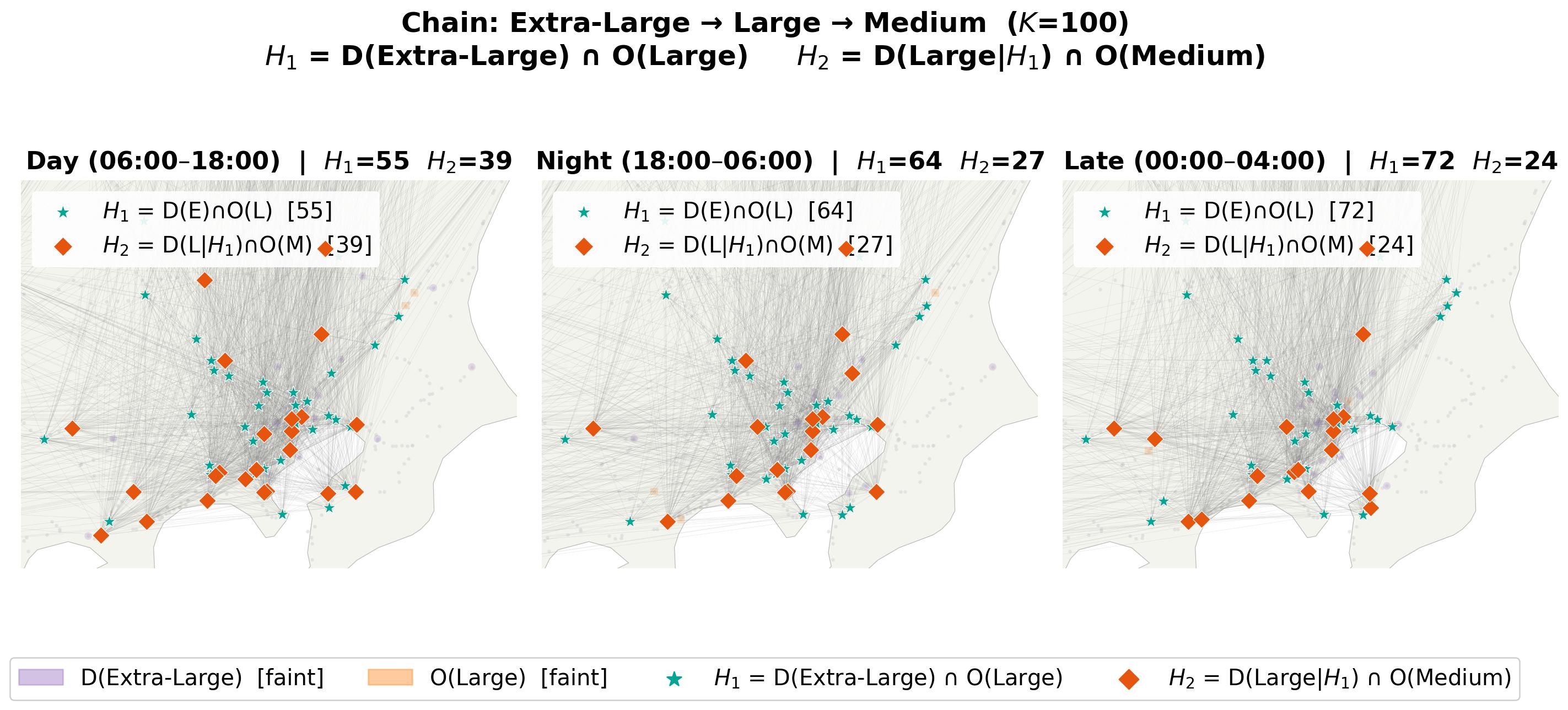}
\caption{Overlapped handoff ICs for the chain of Extra-Large$\to$Large$\to$Medium, zoom-in the Kanto region.}
\label{fig:kanto_h1h2}
\end{figure}

\textbf{Finding 2: Multi-hop relay capacity is highly selective.}
Although first-hop overlap ($H_1/K$) typically reaches 50--75\%,
the second-hop overlap ($H_2/K$) drops sharply to only 10--39\%.
This substantial attenuation indicates that only a limited subset of
interchanges simultaneously serves as transfer hubs between consecutive
freight tiers, revealing the hierarchical organization of the
expressway logistics network. Figure~\ref{fig:kanto_h1h2} illustrates this phenomenon for the
Extra-Large$\rightarrow$Large$\rightarrow$Medium chain ($K=100$)
in the Kanto region. The $H_1$ nodes remain clustered around major
logistics hubs and are relatively stable across time windows, whereas
the $H_2$ nodes are fewer and exhibit greater temporal variation,
reflecting the dynamic nature of second-stage freight distribution.

\textbf{Finding 3: Freight hierarchy becomes increasingly concentrated at night.}
The inferred handoff topology exhibits a clear temporal evolution.
During daytime, relay relationships are distributed across multiple
vehicle-type combinations. As freight activity decreases overnight,
transitions involving Extra-large trucks become increasingly dominant,
with the Extra-large$\rightarrow$Large overlap increasing from 64\%
during daytime to 77\% in the late-night period.
This temporal concentration indicates that nighttime freight operations
gradually converge toward a smaller set of major logistics hubs and
long-haul expressway corridors, while regional distribution activities
become less prominent.

Taken together, the three findings reveal a hierarchical freight
organization embedded in the nationwide expressway network.
Extra-large trucks connect major logistics gateways through
a limited number of long-haul corridors; large trucks  form
the inter-city backbone; and medium trucks  support regional
and last-mile distribution.

\section{Conclusion}
\label{sec:conclusion}
This paper presented a light-weight framework for inferring hierarchical freight topologies from large-scale expressway OD search records. We proposed a vehicle-specific OD Tensor for data modeling. Using the Disparity Filter, we extracted vehicle-specific backbone networks and revealed distinct spatial and temporal features of logistics topologies across the nationwide expressway network. A cross-type handoff analysis further uncovered a latent hierarchical logistics structure connecting major interchange hubs.  The proposed framework demonstrates that large-scale search records can effectively infer nationwide freight topology without relying on ETC or GPS trajectories, providing insights for logistics hub identification, freight corridor planning, and key topologies extractions.
\section{Acknowledgement}
This study was conducted under a joint research project between the University of Tokyo and the East Nippon Expressway Co., Ltd. (NEXCO East). It is also supported by JSPS KAKENHI Grant Number JP25K21205. The data used in this study including historical search logs, and road structure information, were provided by NEXCO East. We gratefully acknowledge the kind support provided by the NEXCO East.
% ================================================================
\bibliography{IEEEabrv,aaai22}

\bibliographystyle{IEEEtran}

\end{document}